\documentclass[nofootinbib,superscriptaddress,aps,prd,showkeys,noshowpacs,onecolumn,10pt]{revtex4}
\usepackage{eurosym}
\usepackage{graphics}
\usepackage{graphicx}
\usepackage{epsf}
\usepackage{bm}
\usepackage{amsmath,amssymb,amsfonts}
\usepackage{latexsym}
\usepackage{enumerate}

\def\be{\begin{equation}}
\def\ee{\end{equation}}

\makeatother

\begin{document}

\title{Learning the Quintessence Scalar Field Dynamics with Physics-Informed
Neural Networks}
\author{Andronikos Paliathanasis}
\email{anpaliat@phys.uoa.gr}
\affiliation{Institute of Systems Science, Durban University of Technology, Durban 4000,
South Africa}
\affiliation{Centro de Investigaci\'on, Innovaci\'on y Creaci\'on (CIIC) \& Departamento de Ciencias Matem\'{a}ticas y F\'{\i}sicas, Facultad de Ingenier\'{i}a, Universidad
Cat\'olica de Temuco, Temuco, Chile}

\begin{abstract}
We reconstruct the dynamics of the quintessence scalar field from late-time
cosmological data using Physics-Informed Neural Networks. We extend the
Cosmo-PINN framework so that the trained solution is consistent with the
cosmological field equations for the quintessence scalar field. Working in
the dimensionless Hubble-normalized variables, we reconstruct the Hubble
function, $H\left( z\right) $, the scalar field parameters $\Omega _{\phi
}\left( z\right) $,~$\Theta \left( z\right) $ and $\lambda \left( z\right)
=-\left( \ln V\right) _{,\phi }$, together with the function $S\left(
\lambda \right) =\lambda ^{2}\left( \Gamma \left( \lambda \right) -1\right) $
\ in which $\Gamma \left( \lambda \right) =\frac{V_{,\phi \phi }V}{\left(
V_{,\phi }\right) ^{2}}$, which determines the cosmological dynamics. We
train the network for different combinations of the dataset. In order to
determine the posterior space for the free parameters we employ the
Hamiltonian Monte Carlo approach with the NUTS sampler. We find that the
posterior median of the $S\left( \lambda \right) $ can be approximated as a
linear function. From the latter we are able to reconstruct the closed-form
expressions for the scalar field potential $V\left( \phi \right) =V_{0}\exp
\left( S_{1}e^{-\alpha _{0}\phi }+\frac{ \beta _{0}}{\alpha _{0}}\phi
\right) $ and $V\left( \phi \right) =V_{0}\exp \left( \frac{\beta _{0}}{2}%
\phi ^{2}+S_{1}\phi \right) $. Finally, we find that the reconstructed
trajectory for $\lambda \left( z\right) $ is consistent with $\lambda \left(
z\right) =0$, within the $68\%$ credible interval. Hence the quintessence
scalar field model and the $\Lambda $CDM are statistically indistinguishable.
\end{abstract}

\maketitle

\section{Introduction}

The recent cosmological observations \cite{desi1,desi2} suggest deviation
from the $\Lambda $CDM and a dynamical character for the dark energy
equation of state parameter, renewing interest in parametric dark energy
models $w_{DE}\left( z\right) ~$\cite{ra1,p1,p2,p3,p4,p5,p6,p7,p8}. The
simplest parametric dark energy model is the Chevallier-Polarski-Linder
(CPL) model, which belongs to the family of $w_{0}w_{a}$CDM models, where
the equation of state parameter is expressed by a Taylor expansion in the
scale factor around its present value. The CPL is a phenomenological model
whose best fit to current data leads to phantom crossing, that is, the $%
w_{DE}\left( z\right) $ crosses the phantom divide line and takes values
lower than the $-1$. Nevertheless, the statistical significance of the CPL
parametrization against the $\Lambda $CDM weakens when higher-order terms of
the Taylor expansion are introduced \cite{nes1}. On the other hand, a global
Bayesian model comparison between the $w_{0}w_{a}$CDM models and the
quintessence \cite{nes2} shows that local improvement in fit from the $%
w_{0}w_{a}$CDM does not survive once the full prior volume is considered in
the Bayesian evidence, thus models without phantom crossing can fit the
cosmological data in a similar way. The latter supports the conclusions made
for the quintessence scalar field \cite{nes3,nes4,nes4a,nes4b,nes4c}, and
other multi-scalar field models \cite{nes5,nes6} without phantom crossing.

From a theoretical point of view, scalar fields provide one of the main
frameworks for the description of dark energy and cosmic acceleration. Among
the plethora of scalar field models, the quintessence scalar field \cite%
{ratra,peebles} introduces one of the simplest mechanisms, where dark energy
is described by a minimally coupled scalar field whose dynamics are
determined by the selection of the self-interaction potential \cite%
{Steinh,Bar00,Sahni,brx}. A wide variety of scalar field potentials have
been introduced in the literature; for a class of hyperbolic potentials, the
quintessence model effectively introduces additional matter components into
the cosmological fluid \cite{q21}, providing a dynamical description of
Chaplygin gas fluids \cite{q18,q19,q20}. The main characteristic of the
quintessence dark energy model is that the equation of state parameter $%
w_{DE}\left( z\right) $ has the phantom divide line as its lower bound, and
the stiff fluid limit as its upper bound when the kinetic term of the scalar
field dominates over the potential component. The quintessence model has an
additional important mathematical feature. It can account for the extra
geometrodynamical degrees of freedom of higher-order and modified theories
of gravity. Indeed, $f\left( R\right) $-gravity, scalar-tensor theories
under the application of a conformal transformation can be rewritten in the
equivalent form of General Relativity with a quintessence scalar field,
where the potential function is related to the $f\left( R\right) $-function,
and/or the coupling function of the scalar-tensor theory \cite{fq0}. Such a
property is exhibited by metric theories, and it also holds in other
geometric frameworks beyond General Relativity, see for instance the
discussion in \cite{fq1}.

The selection of the self-interacting scalar field potential $V\left( \phi
\right) $ is essential for the cosmological model, since different choices
of the potential function can lead to significantly different cosmological
dynamics. Due to the nonlinearity of the cosmological field equations, small
corrections to the potential term can have a dramatic effect on the cosmic
dynamics. This characteristic motivates the need for a methodology to
reconstruct the scalar field potential directly from cosmological
observations. The Gaussian Process (GP) \cite%
{gp1,gp4,gp5,gp6,gp7,gp8,gp9,gp10,gp11,gp14,gp15,gp16} and Artificial Neural
Networks (ANNs) \cite{an1,an2,an3,an4,an5a,an5,an6,an7,an8,an9} are two main
machine learning techniques that have been applied for the model-independent
reconstruction of cosmological parameters. The GP reconstruction is
model-independent, nevertheless, the obtained results are sensitive to the
selection of the kernel, and it suffers from overfitting \cite{gp17,gp18}.
On the other hand, the ANN is a fully data-driven reconstruction approach,
in which, however, the learned solution is not necessarily physically
admissible.

Physics-Informed Neural Networks (PINNs) address this issue by embedding the
field equations directly into the loss function, such that the trained
cosmological parameters satisfy the underlying physical law at every point
of the training domain \cite{pinnp,pinnbook}. There is a plethora of
applications of PINNs in cosmological studies, from solving the background
and perturbation equations \cite{pnn1,pnn5,pnn2,pnn3}; reconstructing
supernova absolute magnitude \cite{pnn6}; performing parameter estimation of
parametric dark energy models \cite{pnn4}; and performing a joint
reconstruction of the Hubble function and of the growth of matter index from
the cosmological data \cite{pnn7}. Recently, the Cosmo-PINN was introduced
for the reconstruction of the Hubble function and the dark energy equation
of state parameter from late-time observational data. The architecture of
the Cosmo-PINN is designed to ensure that the trained solution satisfies the
corresponding field equations at every point of the redshift domain where
the reconstruction takes place \cite{cosmopinn}. In order to avoid
artificial oscillations in the reconstruction related to overfitting,
Chebyshev polynomial expansions are introduced to approximate the Hubble
function. Consistency tests have been performed, showing that the results
are independent of the choice of Chebyshev expansion order. The advantages
of the Cosmo-PINN over standard ANNs were also discussed in \cite{cosmopinn}.

In the following, we work within the framework of the Cosmo-PINN for the
reconstruction of the scalar field dynamics, by reconstructing the
properties of the self-interacting potential. In particular, we impose the
cosmological field equations of the quintessence scalar field model within
the architecture of the Cosmo-PINN. We work with the dimensionless variables
given by the Hubble normalization, and the neural network provides us with
the function $S\left( \lambda \right) =\lambda ^{2}\left( \Gamma \left(
\lambda \right) -1\right) $ \ with $\Gamma \left( \lambda \right) =\frac{%
V_{,\phi \phi }V}{\left( V_{,\phi }\right) ^{2}},$ which defines the
cosmological history and evolution. From the provided function $\Gamma
\left( \lambda \right) $ by the network we can reveal important information
about the nature of the scalar field potential. We remark that $\Gamma
\left( \lambda \right) =1$, correspond to the exponential potential, while $%
\Gamma \left( \lambda \right) =\Gamma _{0}$ with $\Gamma _{0}\neq 1$,
describes the power-law potential. The Cosmo-PINN will reveal any deviation
from the above functional forms. observational data. The structure of the
paper is as follows.

In Section \ref{sec2} we present the basic elements for the cosmological
model of our consideration, which is that of the quintessence scalar field
as dark energy candidate within an isotropic and homogeneous spatially flat
Friedmann--Lema\^{\i}tre--Robertson--Walker (FLRW) geometry. The Hubble
normalization approach is employed and the field equations are written in
the equivalent way of first-order differential equations, where the dynamics
are driven by the function $S\left( \lambda \right) $ related to the scalar
field potential $V\left( \phi \right) $. In Section \ref{sec3} we present
the Physics-Informed Neural Network considered in this work for the
reconstruction of the scalar field dynamics and potential.\ We consider the
Cosmo-PINN as a basis, and we modify the network and the loss part of the
physical law, that is, $\mathcal{L}_{\mathrm{PDE}}$, such that the trained
solution satisfies the cosmological field equations for the quintessence
model. \ 

The main results of the analysis are presented in Section \ref{sec4} where
we reconstruct the physical parameters and the cosmological history using
the Cosmo-PINN for different combinations of the data-sets employed in this
work. In particular, we make use of the Cosmic Chronometers, of the Baryon
Acoustic Oscillations and of different catalogues of Supernova data.\ The
reconstruction approach suggests $S\left( \lambda \right) \simeq S_{0}$, and
from the posterior median of the reconstructed $S\left( \lambda \right) $,
we were able to determine a closed-form function for the scalar field
potential. Moreover, the limit of $\Lambda $CDM is also within the $68\%$
credible interval.\ Finally, in Section \ref{sec5} we summarize our results
and we draw our conclusions.

\section{FLRW Cosmology and Dark Energy}

\label{sec2}

We assume a cosmological model within the framework of General Relativity,
where the universe is described by the spatially flat FLRW\ spacetime with
line element 
\begin{equation}
ds^{2}=-dt^{2}+a^{2}\left( t\right) \left( dx^{2}+dy^{2}+dz^{2}\right) ,
\end{equation}%
where the scale factor $a\left( t\right) $ describes the radius of the
three-dimensional hypersurface.

In the late universe, we consider the cosmological fluid to consist of
pressureless baryonic matter $\rho _{b},~p_{b}=0$, cold dark matter $\rho
_{m},~p_{m}=0$, and a dark energy component described by the quintessence
scalar field with energy density and pressure components \cite{ratra,peebles}
\begin{align}
\rho _{\phi }& =\frac{1}{2}\dot{\phi}^{2}+V(\phi ), \\
p_{\phi }& =\frac{1}{2}\dot{\phi}^{2}-V(\phi ),
\end{align}%
in which $V\left( \phi \right) $ is the scalar field potential which defines
the mass for the scalar field and drives the dynamics.

The gravitational field equations are the Einstein field equations:

\begin{align}
3H^{2}& =\rho _{b}+\rho _{m}+\rho _{\phi }, \\
-2\dot{H}-3H^{2}& =p_{\phi },
\end{align}%
where the equation of state parameter for the total cosmic fluid is defined
as%
\begin{equation}
w_{tot}=\frac{p_{\phi }}{\rho _{b}+\rho _{m}+\rho _{\phi }}.
\end{equation}

Moreover, for the matter fields, the conservation laws are%
\begin{eqnarray}
\dot{\rho}_{b}+3H\rho _{b} &=&0, \\
\dot{\rho}_{m}+3H\rho _{m} &=&0, \\
\dot{\rho}_{\phi }+3H\left( \rho _{\phi }+p_{\phi }\right) &=&0,
\end{eqnarray}%
from which it follows%
\begin{equation}
\rho _{m}=\rho _{m,0}\left( \frac{a}{a_{0}}\right) ^{-3},~\rho _{b}=\rho
_{b,0}\left( \frac{a}{a_{0}}\right) ^{-3},
\end{equation}%
while for the scalar field, the Klein-Gordon equation is recovered%
\begin{equation}
\ddot{\phi}+3H\dot{\phi}+V_{,\phi }=0.
\end{equation}

The equation of state parameter for the dark energy fluid is defined 
\begin{equation}
w_{\phi }=\frac{\dot{\phi}^{2}-2V(\phi )}{\dot{\phi}^{2}+2V(\phi )},
\end{equation}%
thus, by definition, for a real scalar field, $w_{\phi }$ is bounded $%
\left\vert w_{\phi }\right\vert \leq 1$. When the kinetic term $\dot{\phi}%
^{2}$ dominates, i.e. $\dot{\phi}^{2}\gg V\left( \phi \right) $ the upper
bound is reached, $w_{\phi }$ $\simeq 1$, while when the potential term $%
\dot{\phi}^{2}\ll V\left( \phi \right) ~$dominates, the cosmological
constant limit is recovered $w_{\phi }\simeq -1$. Although the quintessence
scalar field has been introduced as dark energy candidate \cite%
{Caldwell98,qq1,qq2,qq3,qq4,qq5}, there are various studies where it was
found that for given potentials $V\left( \phi \right) $, the quintessence
scalar field can unify the dark sector, that is, it can describe the dark
energy and the dark matter \cite%
{mm1,mm2,udm1,udm2,udm3,udm4,Barrow,Urena,sha1,paliopen}.

For an arbitrary potential function $V\left( \phi \right) $, the analytic
solution for the field equations was presented in \cite{mdim1}. Thus for the
cosmological model with dark matter, baryons and radiation, it follows%
\begin{equation}
\phi \left( \omega \right) =\pm \frac{\sqrt{6}}{6\,}\int \left[ \frac{%
dF\left( \omega \right) }{d\omega }-6\rho _{m0}e^{F\left( \omega \right) -%
\frac{\omega }{2}}-6\rho _{b0}e^{F\left( \omega \right) -\frac{\omega }{2}%
}-8\rho _{r}e^{F\left( \omega \right) -\frac{2}{3}\omega }\right]
^{1/2}\!d\omega ,  \label{c.23}
\end{equation}%
\begin{equation}
V\left( \omega \right) =\frac{1}{12}e^{-F\left( \omega \right) }\left( 1-%
\frac{dF\left( \omega \right) }{d\omega }\right) -\frac{1}{2}\rho _{m0}e^{-%
\frac{\omega }{2}}-\frac{1}{2}\rho _{b0}e^{-\frac{\omega }{2}}-\frac{2}{3}%
\rho _{r0}e^{-\frac{2}{3}\omega },  \label{c.24}
\end{equation}%
in which $\omega =6\ln a$ and the background FLRW metric reads 
\begin{equation}
ds^{2}=-e^{F\left( \omega \right) }d\omega ^{2}+e^{\frac{\omega }{3}}\left(
dr^{2}+r^{2}d\theta ^{2}+r^{2}\sin ^{2}\theta d\varphi ^{2}\right) .
\label{c.25}
\end{equation}

\subsection{Hubble normalization}

In terms of the dimensionless variables \cite{copeland}%
\begin{equation}
x=\frac{\dot{\phi}}{\sqrt{6}H}~,~y=\frac{\sqrt{V}}{\sqrt{3}H}~,~\Omega _{m}=%
\frac{\rho _{m}}{3H^{2}}~,~\Omega _{b}=\frac{\rho _{b}}{3H^{2}},~~\lambda =-%
\frac{V_{,\phi }}{V}.
\end{equation}%
the gravitational field equations read%
\begin{align}
\frac{dx}{d\ln a}& =\frac{1}{2}\left( y^{2}\left( \sqrt{6}\lambda -3x\right)
+3x\left( x^{2}-1\right) \right) , \\
\frac{dy}{d\ln a}& =\frac{1}{2}y\left( 3\left( 1+x^{2}-y^{2}\right) -\sqrt{6}%
\lambda x\right) \\
\frac{d\lambda }{d\ln a}& =-\sqrt{6}\lambda ^{2}\left( \Gamma \left( \lambda
\right) -1\right) x,~\Gamma \left( \lambda \left( \phi \right) \right) =%
\frac{V_{,\phi \phi }V}{\left( V_{,\phi }\right) ^{2}}
\end{align}%
with constraint equation%
\begin{equation}
\Omega _{m}+\Omega _{b}+x^{2}+y^{2}=1.
\end{equation}%
\newline

We introduce the polar variables $x=\sqrt{\Omega _{\phi }}\cos \Theta ,~y=%
\sqrt{\Omega _{\phi }}\sin \Theta ~$\cite{paliopen}, where $\Omega _{\phi
}=x^{2}+y^{2}$ is the energy density for the scalar field. The cosmological
field equations in terms of the polar variables read%
\begin{eqnarray}
\frac{d\Omega _{\phi }}{d\ln a} &=&3\Omega _{\phi }\left( \cos \left(
2\Theta \right) \left( \Omega _{\phi }-1\right) \right) ,  \label{ss1} \\
\frac{d\Theta }{d\ln a} &=&-\frac{1}{2}\sin \Theta \left( \sqrt{6\Omega
_{\phi }}\lambda -6\cos \Theta \right) ,  \label{ss2} \\
\frac{d\lambda }{d\ln a} &=&-\sqrt{6\Omega _{\phi }}\lambda ^{2}\left(
\Gamma \left( \lambda \right) -1\right) \cos \Theta .  \label{ss3}
\end{eqnarray}%
where now the equation of state parameter for the quintessence field reads 
\begin{equation}
w_{\phi }=\cos \left( 2\Theta \right) .  \label{ss4}
\end{equation}%
and the constraint (\ref{ss5}) is given as follows%
\begin{equation}
\Omega _{m}+\Omega _{b}+\Omega _{\phi }=1.  \label{ss5}
\end{equation}

Function $\Gamma \left( \lambda \right) $ is essential for the cosmological
model, since it drives the evolution of the cosmological dynamics. $\Gamma
\left( \lambda \right) $ depends on the scalar field potential. Indeed, for
the exponential potential $V\left( \phi \right) =V_{0}e^{-\lambda _{0}\phi }$%
, $\ $we calculate $\Gamma \left( \lambda \right) =1$. On the other hand,
for the power-law potential $V\left( \phi \right) =V_{0}\phi ^{n}$, it
follows $\Gamma \left( \lambda \right) =1-\frac{1}{n}$. Nevertheless for the
function $V\left( \phi \right) =V_{0}\cosh ^{p}\left( r\phi \right) $, we
find~$\Gamma \left( \lambda \right) =1-\frac{1}{p}+\frac{pr^{2}}{\lambda ^{2}%
}$, while for the exponential potential $V\left( \phi \right)
=V_{0}e^{-\lambda _{0}\phi }+V_{1}$, we derive $\Gamma \left( \lambda
\right) =\frac{\lambda _{0}}{\lambda }$.

Consequently, by reconstructing the functional form of $\Gamma \left(
\lambda \right) $ we are able to understand the cosmological dynamics of the
quintessence scalar field and recover the corresponding scalar field
potential $V\left( \phi \right) $.

\section{Physics-Informed Neural Network}

\label{sec3}

To perform the reconstruction of the function $\Gamma \left( \lambda \right) 
$ from the observational data, we consider a Physics-Informed Neural Network
framework (PINN), where the physical laws are embedded directly within the
loss function, such that the training process ensures that the learned
solution satisfies the given physical law at every point of the redshift
domain where the training takes place. Recently, the Cosmo-PINN framework
was introduced \cite{cosmopinn} to perform reconstruction of the dark energy
fluid in the case of parametric dark energy model. The Cosmo-PINN allows the
reconstruction of the Hubble function $H\left( z\right) $ from late-time
observational data, as well as the dark energy equation of state parameter $%
w_{DE}\left( z\right) $, and the evolution of the dark energy density
parameter $\Omega _{DE}\left( z\right) $.

For the quintessence scalar field, and the reconstruction of the function $%
\Gamma \left( \lambda \right) $, the trained solution should satisfy the
cosmological field equations (\ref{ss1})-(\ref{ss5}). Thus, the loss
function for the Cosmo-PINN should be modified in order to include the laws
of motion, and the network should be trained on the new dynamical variables.

\subsection{Cosmo-PINN: Network Architecture for the\ Quintessence Scalar
field}

The loss function of the Cosmo-PINN is defined as

\begin{equation}
\mathcal{L}_{\mathrm{PINN}}=\mathcal{L}_{\mathrm{PDE}}+\mathcal{L}_{\mathrm{%
DATA}}+\mathcal{L}_{\mathrm{IC}}+\mathcal{L}_{\mathrm{SP}}+\mathcal{L}_{%
\mathrm{bounds}},
\end{equation}%
in which $\mathcal{L}_{\mathrm{PDE}}$ corresponds to the physical law, $%
\mathcal{L}_{\mathrm{DATA}}$ is the loss part for the data, $\mathcal{L}_{%
\mathrm{IC}}$ describes the initial conditions, $\mathcal{L}_{\mathrm{SP}}$
introduces smooth penalties, and $\mathcal{L}_{\mathrm{bounds}}$ corresponds
to the boundary conditions, such that the solution is physically admissible.

The loss term which corresponds to the physical law, that is, $\mathcal{L}_{%
\mathrm{PDE}}$ is defined as \cite{cosmopinn} 
\begin{equation}
\mathcal{L}_{\mathrm{PDE}}=\frac{\mu _{\mathrm{PDE}}}{2N_{c}}%
\sum_{i=1}^{N_{c}}\!\left( \mathcal{R}_{1}^{2}(x_{i})+\mathcal{R}%
_{2}^{2}(x_{i})+\mathcal{R}_{3}^{2}(x_{i})+\mathcal{R}_{4}^{2}(x_{i})\right)
,
\end{equation}%
in which 
\begin{eqnarray}
\mathcal{R}_{1} &:&\frac{(1+xz_{\max })\,}{z_{\max }}\frac{d\Omega _{\phi }}{%
dx}+3\Omega _{\phi }\left( \cos \left( 2\Theta \right) \left( \Omega _{\phi
}-1\right) \right) =0 \\
\mathcal{R}_{2} &:&\frac{(1+xz_{\max })\,}{z_{\max }}\frac{d\Theta }{dx}-%
\frac{1}{2}\sin \Theta \left( \sqrt{6\Omega _{\phi }}\lambda -6\cos \Theta
\right) =0 \\
\mathcal{R}_{3} &:&\frac{(1+xz_{\max })\,}{z_{\max }}\frac{d\lambda }{dx}-%
\sqrt{6\Omega _{\phi }}S\left( \lambda \right) \cos \Theta =0 \\
\mathcal{R}_{4} &:&\quad \frac{(1+xz_{\max })\,}{z_{\max }}\,\frac{dH}{dx}-%
\frac{3}{2}\!\left( 1+\cos \left( 2\Theta \right) \,\Omega _{\phi }\right)
H=0,
\end{eqnarray}%
in which $x=\frac{z}{z_{\max }}$ is the normalized variable, and $z_{\max }$
is the maximum value for the redshift as provided by the datasets and $x\in %
\left[ 0,1\right] $ and $S\left( \lambda \right) =\lambda ^{2}\left( \Gamma
\left( \lambda \right) -1\right) $.

In order for the trained solution to satisfy the initial condition for the
Hubble function we assume the expression \cite{cosmopinn} 
\begin{equation}
H\left( x\right) =H_{0}\,\exp \left[ x\,N_{H}(x)\right] ,
\end{equation}%
in which $H_{0}$ is the Hubble function at the present and%
\begin{equation}
N_{H}(x)=\sum_{n=0}^{N}c_{n}^{(H)}\,T_{n}(2x-1),
\end{equation}%
is a Chebyshev polynomial expansion, and coefficients $c_{n}^{(H)}$ are
trained variables \cite{cheb1}. The Chebyshev polynomial have been
introduced in order to reduce the effects of overfitting. \ Furthermore, for
the rest of the trained functions, we assume the trained solution to be%
\begin{eqnarray}
\Omega _{\phi } &=&\Omega _{\phi 0}+xN_{\phi }\left( x\right) , \\
\Theta &=&\Theta _{0}+xN_{\Theta }\left( x\right) , \\
\lambda &=&\lambda _{0}+xN_{\lambda }\left( x\right) ,
\end{eqnarray}%
in which~$\Omega _{\phi 0},~\Theta _{0}$ and $\lambda _{0}$ are the initial
conditions, and $N_{\phi }\left( x\right) $, $N_{\Theta }\left( x\right) $
and $N_{\lambda }\left( x\right) $ are the functions trained by the neural
network. We remark that the Chebyshev polynomial are used only for the
reconstruction of the Hubble function. Function $S\left( \lambda \right) $
is reconstructed by a smaller second neural network where initially we
assume that $S\left( \lambda \right) $ describes the exponential potential
at each point at the beginning of the training. The unique training signal
is given by the $\mathcal{R}_{3}$, and there is no additional loss function.
Thus, any deviation from the $S\left( \lambda \right) =0$, is provided by
the reconstruction of the first network.

In the following, we employ late-time observational data, specifically we
consider, direct measurements of the Hubble parameters as given by the
Cosmic Chronometers (CC) \cite{co01,co02}, the Baryon Acoustic Oscillations
(BAO) from the Dark Energy Spectroscopic Instrument (DESI DR2) \cite%
{desi1,desi2} and three catalogues for the Supernova data (SNIa), that is,
the PantheonPlus (PP) catalogue without the SH0ES Cepheid calibration \cite%
{pp1}, the Union3.0 (U3) \cite{union3} and the recent DES-Dovekie (DESD) 
\cite{desd}. The contribution of the datasets to the total loss is given by
the $\mathcal{L}_{\mathrm{DATA}}\,$defined as 
\begin{equation}
\mathcal{L}_{\mathrm{DATA}}=\mu _{\mathrm{CC}}\,\mathcal{L}_{\mathrm{CC}%
}+\mu _{\mathrm{BAO}}\,\mathcal{L}_{\mathrm{BAO}}+\mu _{\mathrm{SN}}\,%
\mathcal{L}_{\mathrm{SN}},
\end{equation}%
where $\mu _{\mathrm{I}}$ are the corresponding data weights, and the loss
terms are defined as\ \cite{cosmopinn}%
\begin{equation}
\mathcal{L}_{\mathrm{CC}}=\frac{1}{N_{\mathrm{CC}}}\chi _{\mathrm{CC}}^{2},
\end{equation}%
\begin{eqnarray}
\mathcal{L}_{\mathrm{BAO}} &=&\gamma ^{2}\ln \!\left( 1+\frac{1}{\gamma ^{2}}%
\frac{\chi _{\mathrm{BAO}}^{2}}{N_{\mathrm{BAO}}}\right) ,  \notag \\
\mathcal{L}_{\mathrm{SN}} &=&\gamma ^{2}\ln \!\left( 1+\frac{1}{\gamma ^{2}}%
\frac{\chi _{\mathrm{SNI}_{a}}^{2}}{N_{\mathrm{SNI}_{a}}}\right) ,
\end{eqnarray}%
In the latter two loss functions, the logarithmic cap has been introduced to
avoid a dominance of the high values of $\chi _{\mathrm{DATA}}^{2}$ at the
initial states of the training, and $\gamma $ is a normalized parameter,
which we consider to be $\gamma >1$.

As far as the baryons are concerned, we express $\Omega _{b}(z)=\frac{\omega
_{b}\,(1+z)^{3}}{H(z)^{2}}$, in which $\omega _{b}$ is the value given by
the Planck 2018 collaboration \cite{planck18}. The initial conditions $%
\Omega _{\phi 0}$,~$\Theta _{0}$ and $\lambda _{0}$ and the cosmological
parameters $H_{0},~r_{drag}$, are free parameters that the network learn,
with soft priors, where the contribution in the total loss is given by
expression%
\begin{eqnarray}
\mathcal{L}_{\mathrm{IC}} &=&\frac{\mu _{H_{0}}}{2}\left( \frac{H_{0}^{%
\mathrm{PINN}}-H_{0}}{\sigma _{H_{0}}}\right) ^{2}+\frac{\mu _{r_{\mathrm{%
drag}}}}{2}\left( \frac{r_{\mathrm{drag}}^{\mathrm{PINN}}-r_{\mathrm{drag}}}{%
\sigma _{r_{\mathrm{drag}}}}\right) ^{2}  \notag \\
&&+\frac{\mu _{\Omega _{m0}}}{2}\left( \frac{\Omega _{\phi 0}^{\mathrm{PINN}%
}-\Omega _{\phi 0}}{\sigma _{\Omega _{\phi 0}}}\right) ^{2}+\frac{\mu
_{\Theta _{0}}}{2}\left( \frac{\Theta _{0}^{\mathrm{PINN}}-\Theta _{0}}{%
\sigma _{\Theta _{0}}}\right) ^{2}+\frac{\mu _{\lambda _{0}}}{2}\left( \frac{%
\lambda _{0}^{\mathrm{PINN}}-\lambda _{0}}{\sigma _{\lambda _{0}}}\right)
^{2}.
\end{eqnarray}%
Finally, due to the nature of the physical law, the $\mathcal{L}_{\mathrm{%
bounds}}$ introduces the constraint equation (\ref{ss5})\ such that the
network provides $\Omega _{m}$ subject to the requirement that the solution
is physically admissible, i.e. $\left\vert \Omega _{m}\right\vert \leq 1$.
In this study, $\mathcal{L}_{\mathrm{SP}}$ provides weak constraints on the
reconstructed Hubble function only.

\subsection{Training}

For the training process we consider that the main network consists of four
hidden layers with 32 neurons each while the second network that provides $%
S\left( \lambda \right) $ consists of hidden layers of 8 neurons each. For
both networks the activation function is the $\tanh $. We consider two
phases in the training process, an Adam optimizer and the L-BFGS optimizer
epoch. The Adam optimizer is employed for 10000 epochs and the L-BFGS
optimizer is applied for up to 200 epochs, with early stopping when the
total loss reaches a minimum.

Furthermore, the loss weights$~\mu _{\mathrm{PDE}}$, $\mu _{\mathrm{CC}}$, $%
\mu _{\mathrm{BAO}}$ and $\mu _{\mathrm{SN}}${} are dynamical, and they
evolve by the GradNorm method \cite{gradnorm} of the first 5000 epochs of
the Adam optimizer. Then the weights remain fixed for the rest of the
training. Last, the Hubble function $N_{H}(x)$ is expressed by the
fifth-order expansion of the Chebyshev polynomial.

\subsection{Posterior Uncertainties}

In order to determine the uncertainties of the determined functions, that
is, $H\left( z\right) $ and $\Omega _{\phi }\left( z\right) $,~$\Theta
\left( z\right) ,~\lambda \left( z\right) $ and $S\left( \lambda \right) $
we consider the reconstructed solution as given by the L-BFGS optimizer and
we apply the Hamiltonian Monte Carlo (HMC) \cite{hmc1} approach by
considering the NUTS sampler \cite{hmc2}. The sampled parameters are the
cosmological parameters$~H_{0},r_{drag},~\Omega _{\phi 0},~\Theta _{0}$ and $%
\lambda _{0}$, and the coefficients of the Chebyshev polynomials and the
weights of the last layer of the main network which provide the cosmological
parameters and of the second network which gives $S\left( \lambda \right) $.
Priors are placed on the cosmological parameters and the initial conditions,
and the log-likelihood combination contribution from the cosmological data.
Propagating the posterior samples through the network we obtain 68\% and
95\% credible intervals on the reconstructed functions.

\section{Reconstruction of the Quintessence Scalar Field Potential}

\label{sec4}

We perform the training for the following data combinations CC+BAO (No SNIa)
and CC+BAO+SNIa, where the SNIa dataset is given by the PP or the U3 or the
DD catalogue. For the training process, the initial conditions of the
cosmological parameters are considered to be $%
H_{0}=67.5~km~s^{-1}~Mpc^{-1},~r_{drag}=147.1~Mpc.~\Omega _{\phi
0}=0.650,~\Theta _{0}=1.00$ and $\lambda _{0}=1.5$.

\begin{figure}[tbph]
\centering\includegraphics[width=0.5\textwidth]{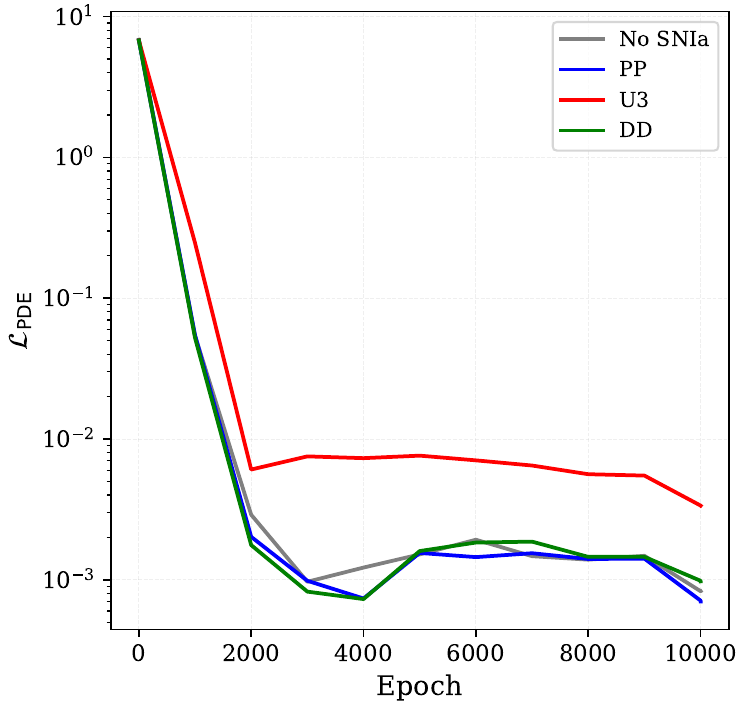}
\caption{Evolution of the PDE loss parameter for the different data
combinations.}
\label{fig1}
\end{figure}

\begin{figure}[tbph]
\centering\includegraphics[width=1\textwidth]{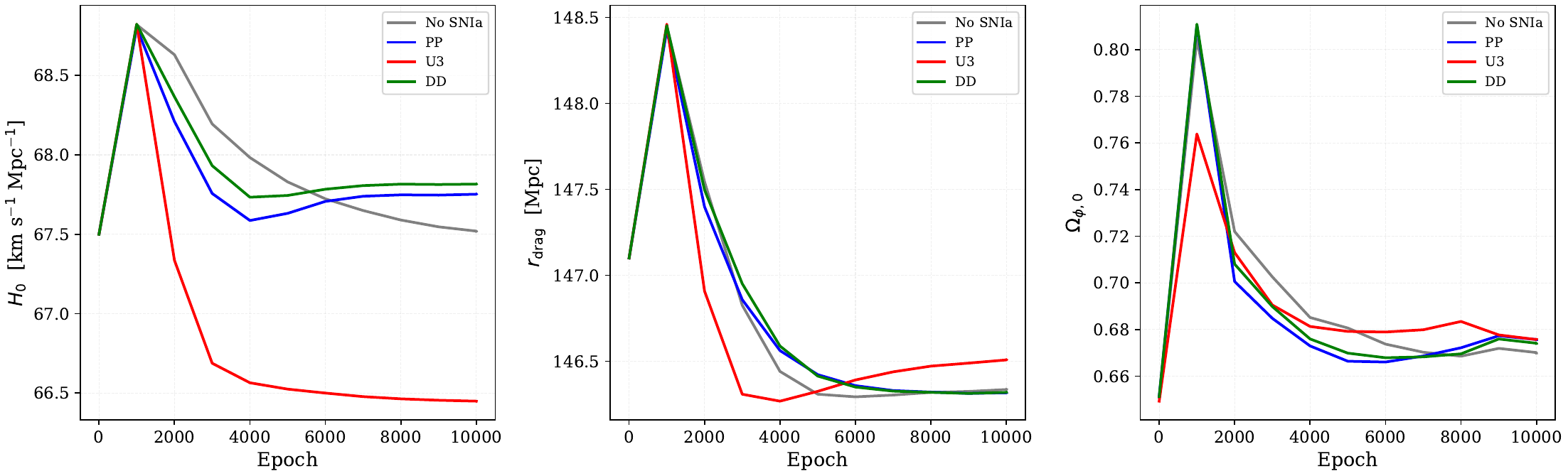}
\caption{Training trajectories of the cosmological parameters $H_{0},$ $r_{%
\mathrm{drag}}$ and $\Omega _{\protect\phi 0}$, for the four different
dataset combinations. The figures indicate that the trajectories reach
consistent values before the Adam optimizer epoch ends. }
\label{fig2}
\end{figure}

In Fig. \ref{fig1} we present the evolution of the $\mathcal{L}_{\mathrm{PDE}%
}$ during the training period, for the four-different data combinations.\
From the figure we conclude that the reconstructed solution satisfy the
equations of motion for the quintessence scalar field. Furthermore, in Fig. %
\ref{fig2} we present the evolution of the $H_{0},~r_{drag}$ and $\Omega
_{\phi 0}$, during the training process, from which we observe that the
physical parameters converge before the Adam optimizer epoch ends.

\begin{figure}[tbph]
\centering\includegraphics[width=0.8\textwidth]{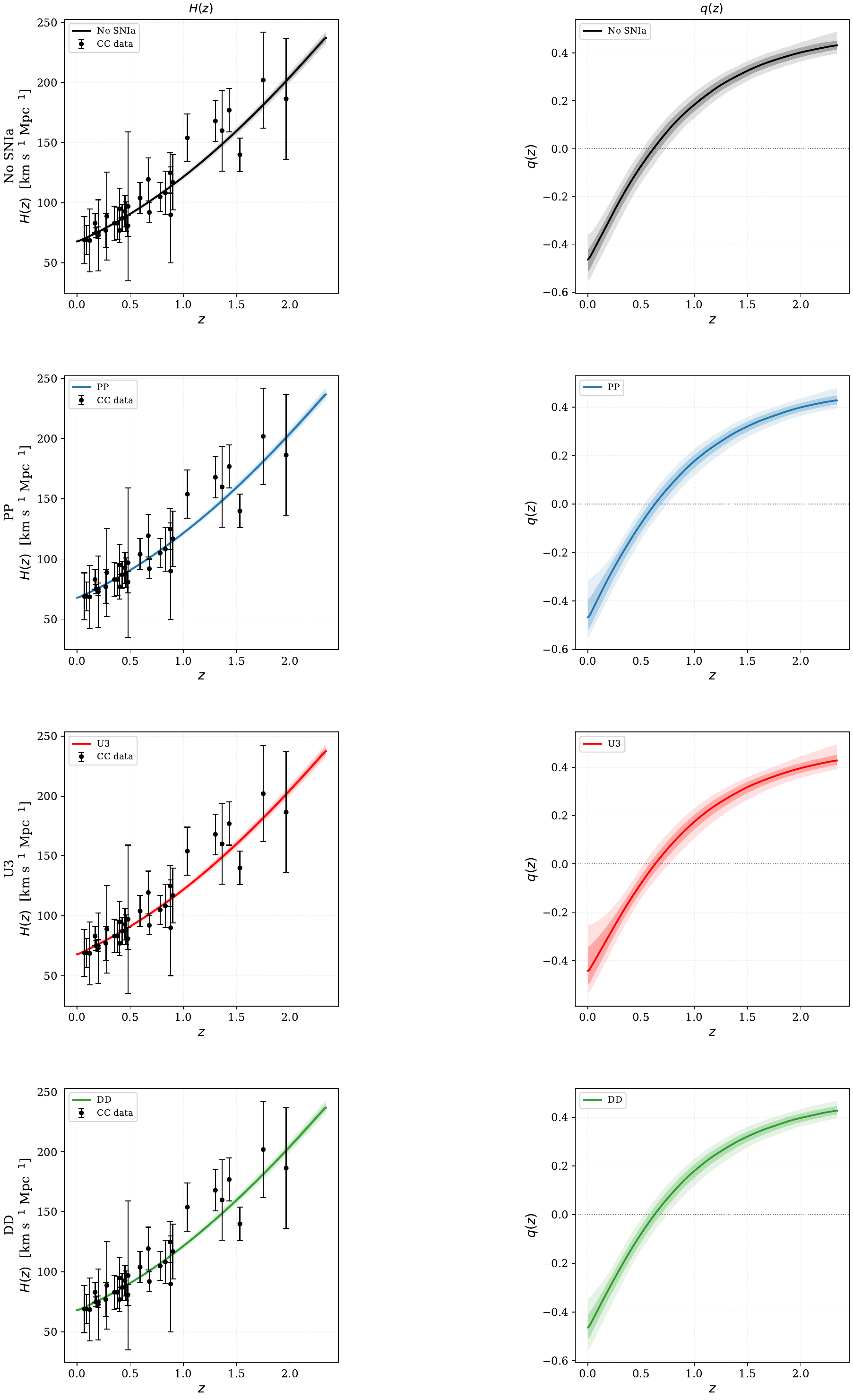}
\caption{Reconstruction of the Hubble function $H\left( z\right) $ and
deceleration parameter $q\left( z\right) =-1-\frac{\dot{H}}{H^{2}},$ for the
four different datasets. Bands are for the $68\%$ and $95\%$ credible
intervals.}
\label{fig3}
\end{figure}

\begin{figure}[tbph]
\centering\includegraphics[width=1\textwidth]{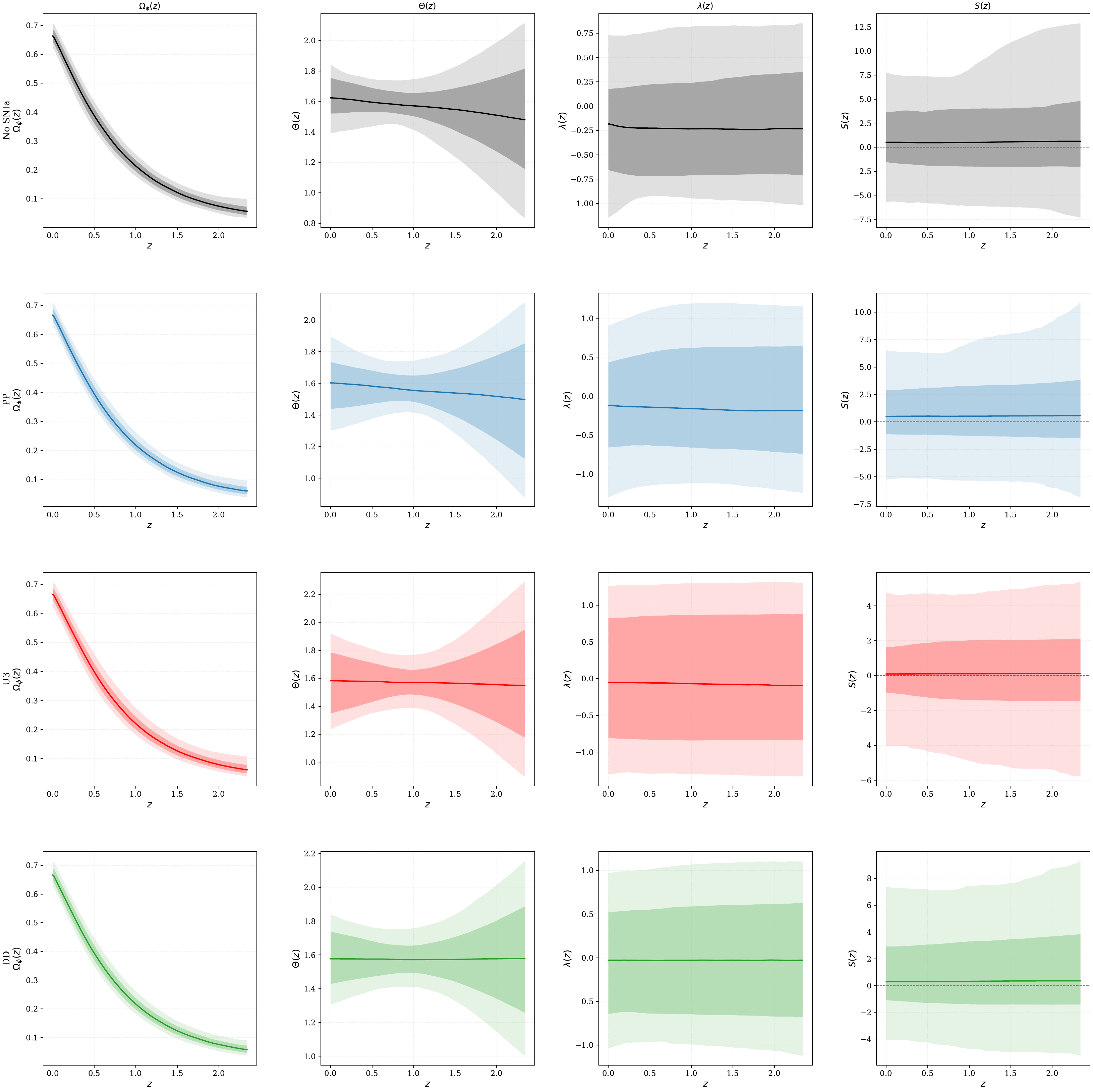}
\caption{Evolution of the training functions $\Omega _{\protect\phi }\left(
z\right) ,~\Theta \left( z\right) $, $\protect\lambda \left( z\right) $ and $%
S\left( z\right) $ as provided by the Cosmo-PINN. \ Bands are for the $68\%$
and $95\%$ credible intervals.}
\label{fig4}
\end{figure}

After the application of the HMC algorithm, in Fig. \ref{fig3} we present
the reconstruction of the Hubble function $H\left( z\right) $ and of the
deceleration parameter $q\left( z\right) $ as obtained from the training
process for the four different dataset combinations. In Fig. \ref{fig4}, we
present the learned functions for the $\Omega _{\phi }\left( z\right)
,~\Theta \left( z\right) $ and $\lambda \left( z\right) $ as provided by the
main neural network. We observe that the behaviour of the trained functions
is similar for all the dataset combinations, with a small difference in the
trained value of $\lambda _{0}$ when the U3 catalogue is employed. The
trajectories of $\lambda \left( z\right) $ suggest a small change for
parameter $\lambda $, which means that the learned solution is near a
stationary point. Furthermore, from Fig.~\ref{fig4} we observe that $\lambda
\left( z\right) =0$ is within the $68\%$ credible interval, suggesting that
the quintessence scalar-field model is statistically indistinguishable from
the $\Lambda $CDM for the late time data.

\begin{figure}[tbph]
\centering\includegraphics[width=1\textwidth]{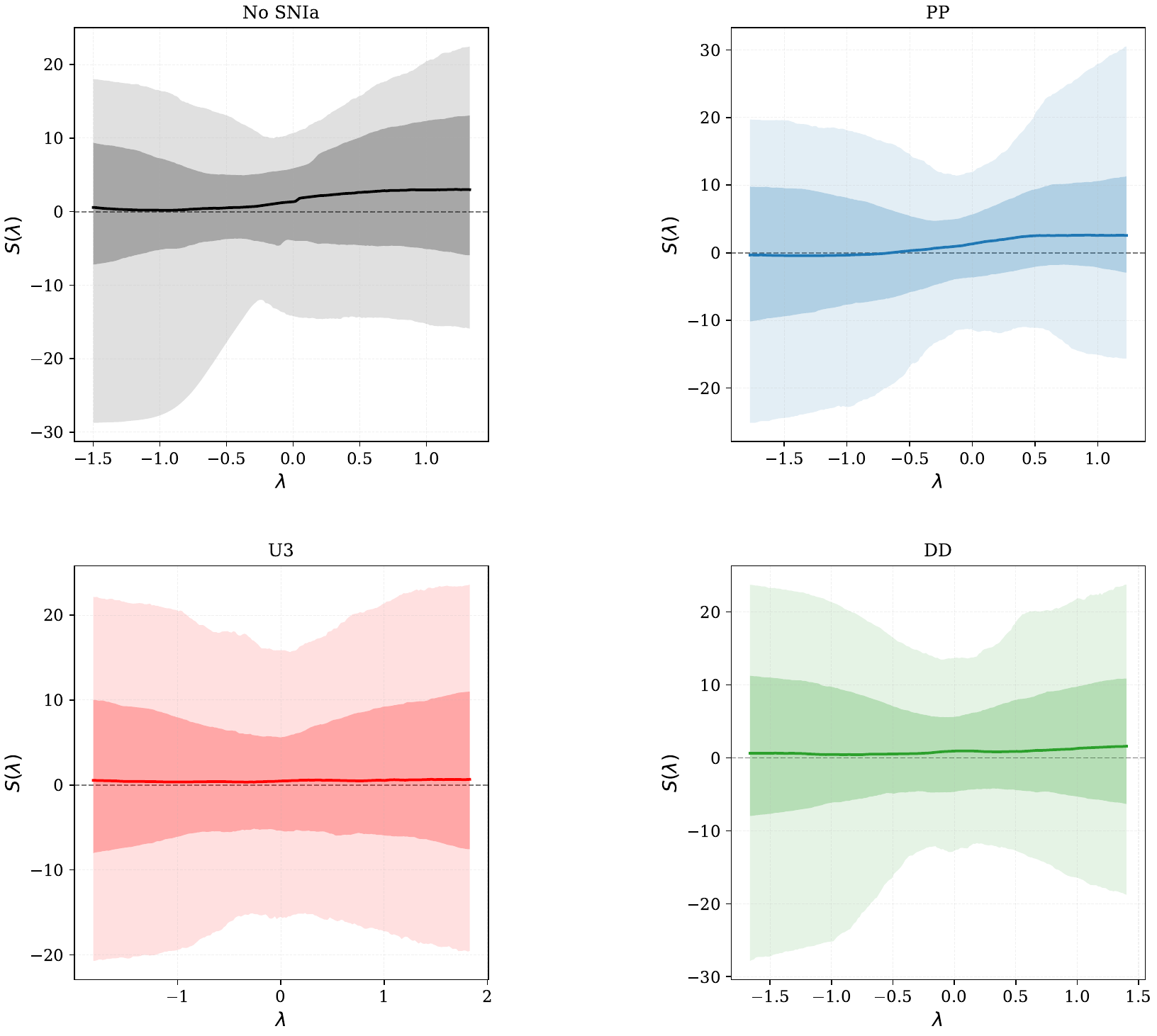}
\caption{Reconstruction of the function $S\left( \protect\lambda \right) $
for the four datasets. The dashed horizontal line corresponds to the
exponential potential $S\left( \protect\lambda \right) =0$. \ Bands are for
the $68\%$ and $95\%$ credible intervals.}
\label{fig4a}
\end{figure}

Nevertheless, from Fig. \ref{fig4a} where the trained function $S\left(
\lambda \right) $ is given, we observe that the exponential potential is
within the $68\%$ limit of the credible intervals, for all the data
combinations.

In Table \ref{con1} we present the posterior mean and the $68\%$ credible
intervals as provided by the HCM for the cosmological parameters and the
initial conditions. \ 

\begin{table}[tbp] \centering%
\caption{Posterior mean and 68\% credible intervals for the cosmological
parameters and the initial conditions.}%
\begin{tabular}{lccccc}
\hline\hline
\textbf{Dataset} & $H_{0}$\textbf{\ [km s}$^{-1}$\textbf{\ Mpc}$^{-1}$%
\textbf{]} & $\mathbf{\Omega }_{m0}$ & $r_{\mathrm{drag}}$\textbf{\ [Mpc]} & 
$\mathbf{\Theta }_{0}$ & $\mathbf{\lambda }_{0}$ \\ \hline
\textbf{No SNIa} & $67.595_{-0.859}^{+0.815}$ & $0.281_{-0.022}^{+0.022}$ & $%
146.988_{-1.212}^{+0.872}$ & $1.628_{-0.107}^{+0.127}$ & $%
-0.220_{-0.436}^{+0.395}$ \\ 
\textbf{PP} & $67.613_{-0.774}^{+0.807}$ & $0.278_{-0.021}^{+0.021}$ & $%
146.908_{-1.326}^{+1.181}$ & $1.597_{-0.158}^{+0.139}$ & $%
-0.123_{-0.538}^{+0.555}$ \\ 
\textbf{U3} & $67.498_{-0.670}^{+0.679}$ & $0.281_{-0.021}^{+0.021}$ & $%
146.531_{-1.384}^{+1.371}$ & $1.578_{-0.229}^{+0.206}$ & $%
-0.028_{-0.779}^{+0.856}$ \\ 
\textbf{DD} & $67.830_{-0.705}^{+0.745}$ & $0.279_{-0.023}^{+0.023}$ & $%
146.851_{-1.416}^{+1.370}$ & $1.581_{-0.152}^{+0.158}$ & $%
-0.047_{-0.594}^{+0.571}$ \\ \hline\hline
\end{tabular}%
\label{con1}%
\end{table}%

We remark that the credible space for the $S\left( \lambda \right) $\ is
wide. This is due to the the obtained value $\Theta _{0}$, where $\cos
\Theta _{0}\simeq 0$, thus the scalar field is nearly frozen and $\lambda $\
is weakly dependent to $S\left( \lambda \right) $\ from the residual $R_{3}$%
. Thus, the late-time data provide only a weak constraint on $S\left(
\lambda \right) $, and a wide family of functions can be within the $68\%$\
credible interval. In what we follows we assume that $S\left( \lambda
\right) $\ is a linear function, and we use it to describe only the
posterior median.

\subsubsection{Scalar field reconstruction}

We observe that the reconstructed functions $Y=S\left( \lambda \right) $,
are linear functions of the form $Y=\alpha _{0}\lambda +\beta _{0}$ where $%
\alpha _{0},~\beta _{0}$ are constant. The latter leads to the differential
equation%
\begin{equation*}
V_{,\phi \phi }V-V_{,\phi }^{2}+\alpha _{0}V_{,\phi }V-\beta _{0}V^{2}=0
\end{equation*}%
with solution%
\begin{equation*}
V\left( \phi \right) =V_{0}\exp \left( S_{1}e^{-\alpha _{0}\phi }+\frac{%
\beta _{0}}{\alpha _{0}}\phi \right) ,~\alpha _{0}\neq 0
\end{equation*}%
or%
\begin{equation*}
V\left( \phi \right) =V_{0}\exp \left( \frac{\beta _{0}}{2}\phi
^{2}+S_{1}\phi \right) ,~\alpha _{0}=0\text{.}
\end{equation*}

\bigskip

For $\alpha _{0}=0$, the potential has the two limits, 
\begin{equation}
V\left( \phi \right) =%
\begin{Bmatrix}
V_{0}\exp \left( \frac{\beta _{0}}{2}\phi ^{2}\right) ~,~\left\vert \phi
\right\vert >>1 \\ 
V_{0}\exp \left( S_{1}\phi \right) ~,~\left\vert \phi \right\vert <<1%
\end{Bmatrix}%
\text{.}
\end{equation}%
The case where the potential is asymptotically described by the form $%
V\left( \phi \right) =V_{0}\exp \left( \frac{\beta _{0}}{2}\phi ^{2}\right) $
has been investigated before as an inflationary model arising from
supergravity \cite{brx,bar2}. We point out that the latter functions
represent only a family of models, and not all the possible scalar field
models which are described by the reconstructed $S\left( \lambda \right) $. 

Last but not least, it is important to mention that the limit $\lambda
\left( z\right) =0$, also lies within the $68\%$\ credible intervals, which
means that these datasets cannot distinguish between the exponential
potential and the $\Lambda $CDM potential. This is in agreement with the
analysis obtained before in \cite{cosmopinn} where for the reconstructed
parametric dark energy model with $w_{DE}\left( z\right) \geq -1$, the
cosmological constant limit is always within the $1\sigma $\ regime. 

\section{Conclusions}

\label{sec5}

In this study we extended the Cosmo-PINN framework to reconstruct the
dynamics of the quintessence scalar field as dark energy candidate, directly
from the late-time observational data, by imposing the cosmological field
equations as physical constraints within loss function of the neural
network. By using the CC, the BAO measurements from DESI DR2 and SNIa data,
we reconstructed the Hubble function $H\left( z\right) $, and the dynamical
variables $\Omega _{\phi }\left( z\right) ,~\Theta \left( z\right) ,~\lambda
\left( z\right) $, which describe the quintessence scalar field, as well as
the function $S\left( \lambda \right) $ that determines the scalar field
potential. We employed four different combinations of the data sets, and for
each training we found that the $S$ is consistently well defined by a linear
function of $\lambda $. \ From the expression $S\left( \lambda \right)
=\alpha _{0}\lambda +\beta _{0}$, where $\alpha _{0}$ and $\beta _{0}$ are
obtained by fitting the posterior median of$~S\left( \lambda \right) $, \ we
derive the differential equation satisfied by the potential and solved it to
obtain a closed form expression for the scalar field potential.

\begin{figure}[tbph]
\centering\includegraphics[width=0.5\textwidth]{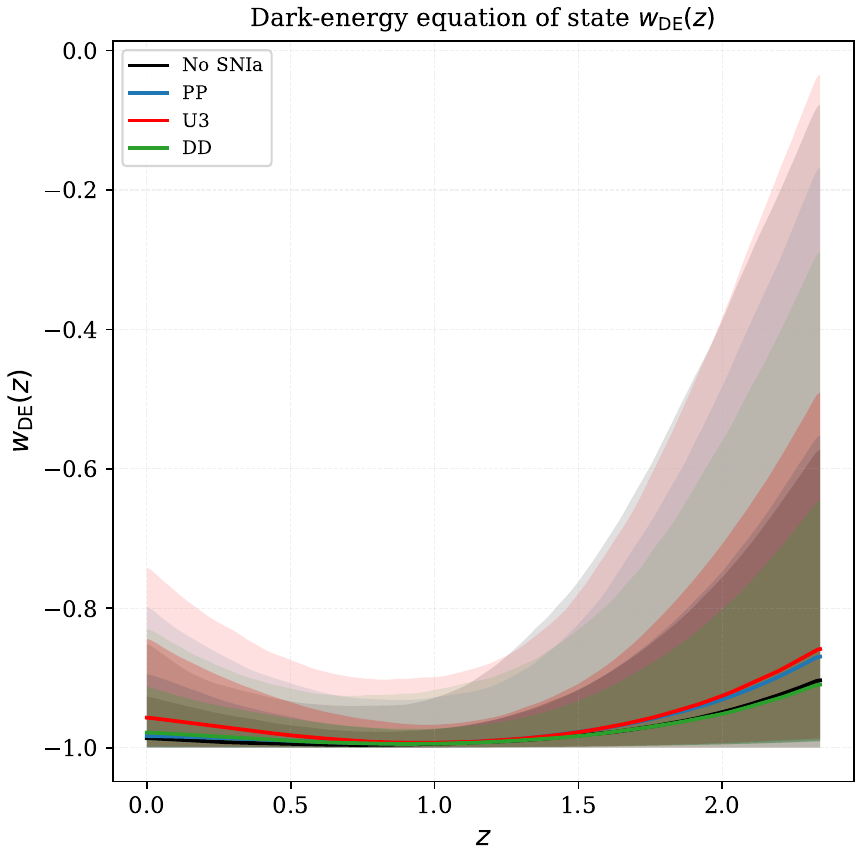}
\caption{Evolution of the trained $w_{\protect\phi }\left( z\right) $ as
provided by the neural network for all the data combinations. Bands are for
the $68\%$ and $95\%$ credible intervals.}
\label{fig07}
\end{figure}

The results obtained in this work indicate that the Cosmo-PINN framework can
be used to reconstruct cosmological models beyond the cosmic expansion
history alone, by inferring the dynamical behaviour of the quintessence
scalar-field potential. The observed linear behaviour of $S\left( \lambda
\right) $ is valid across all data combinations considered. Both the
exponential quintessence models and the $\Lambda $CDM limit, i.e. $\lambda
\left( z\right) =0$, lie within the same degeneracy class at the level of
the reconstructed solution, rather than being distinguishable within the
specific observational data. This conclusion can be easily observed from the
trained $w_{\phi }\left( z\right) $ as presented in Fig. \ref{fig07} for all
the data combinations. The consistency of this behaviour across datasets
indicates that it is systematic and not an artifact of the neural network
reconstruction. This is further supported by the structure of the Cosmo-PINN 
\cite{cosmopinn} where the results are independent of the order of the
Chebyshev polynomial.

Posterior uncertainties on the reconstructed functions were obtained using
the NUTS sampler in the HMC approach, centred around the trained solution.
The resulting $68\%$ and $95\%$ credible intervals were propagated through
the physics module to construct posterior bands for the trained functions,
i.e. $H\left( z\right) ,~\Omega _{\phi }\left( z\right) ,~\Theta \left(
z\right) ,~\lambda \left( z\right) $ and $S\left( \lambda \right) $, by
evaluating the physics module on each posterior sample. This procedure,
however, is not equivalent to a fully Bayesian treatment of the network,
where the full set of network parameters would be sampled during training
rather than fixed at a single optimized solution and subsequently explored
locally with HMC. A full Bayesian analysis of this kind, extended to
propagate uncertainty through to the reconstructed scalar-field potential $%
V\left( \phi \right) $\ is beyond the scope of the present work and will be
performed elsewhere.\ Nevertheless, we tested the sensitivity of the
reconstructed functions and of their credible intervals to the choice of the
soft priors and of the initial conditions. We find that the results are only
weakly sensitive, and the reconstructed functions are statistically
equivalent for the different initial conditions and priors considered.
Therefore, the obtained results are statistically stable, and considering
only the last layer of the network for the HMC analysis does not affect the
reconstructed functions. 

This methodology can be considered for the reconstruction of the free
functions within the framework of modified theories of gravity, such as $%
f\left( R\right) $, $f\left( T\right) $,~$f\left( Q\right) $ theories, where
these functions would be obtained through a reconstruction by using the
Cosmo-PINN framework. However, background observables alone cannot
distinguish between the different dark energy and gravitational theories.
The inclusion of measurements of the growth of matter perturbations, such as
the redshift-space distortion should be considered, since they allow the
exploration of deviations between the different gravitational models. This
will be explored elsewhere.

\textbf{Data Availability Statement: }Data are available on reasonable
request.

\textbf{Code Availability Statement: }Code will be made available on
reasonable request.

\textbf{Conflict of interest: }The author declares that there is no conflict
of interest.

\begin{acknowledgments}
This work was partially supported by FONDECYT Grant 1240514.
\end{acknowledgments}

\end{document}